\documentclass[aps,prl,twocolumn,nofootinbib]{revtex4-2}

\usepackage{amsmath,amssymb}
\usepackage{xcolor}
\usepackage{tikz}
\usetikzlibrary{positioning,arrows.meta,calc,decorations.pathmorphing}
\usepackage[colorlinks=true,allcolors=blue]{hyperref}
\usepackage{orcidlink}

\definecolor{cutcol}{rgb}{0.45,0.45,0.45}

\newcommand{\NFour}{\mathcal{N}=4}
\newcommand{\Qt}{\mathsf{Q}}
\newcommand{\St}{\mathsf{S}}
\newcommand{\gr}{\operatorname{gr}}
\newcommand{\len}{\operatorname{len}}
\newcommand{\SDR}{\mathcal{S}_{\rm DR}}
\newcommand{\Sym}{\operatorname{Sym}}
\newcommand{\tr}{\operatorname{tr}}
\newcommand{\CT}{\operatorname{CT}_\epsilon}
\newcommand{\pp}{\operatorname{pp}_\epsilon}
\newcommand{\Tt}{\mathcal{T}}
\newcommand{\Ss}{\mathcal{Y}}
\newcommand{\MSbar}{\overline{\rm MS}}
\newsavebox{\figbox}
\newcommand{\figsize}[1]{\typeout{FIGSIZE #1 \the\wd\figbox\space\the\ht\figbox\space\the\dp\figbox}}
\tikzset{fone/.style={line width=0.6pt, font=\footnotesize},
  blob/.style={circle, draw, fill=gray!12, minimum size=6.5mm, inner sep=0pt, font=\footnotesize},
  cutline/.style={red!70!black, dashed, line width=0.8pt},
  plabel/.style={font=\small},
  gluon/.style={decorate, decoration={coil, amplitude=1.6pt, segment length=2.6pt, aspect=0.7, pre length=1.5pt, post length=1.5pt}},
  scalar/.style={dashed, dash pattern=on 2.2pt off 1.6pt},
  susy/.style={postaction={draw, decorate, decoration={coil, amplitude=1.6pt, segment length=2.6pt, aspect=0.7, pre length=1.5pt, post length=1.5pt}}},
  opvertex/.style={circle, draw, fill=white, inner sep=0pt, minimum size=3.2mm, path picture={\draw (path picture bounding box.south west) -- (path picture bounding box.north east) (path picture bounding box.north west) -- (path picture bounding box.south east);}}}
\newcommand{\figtopo}[1]{%
  \node[blob] (O) at (0,0) {$O$};
  \node[blob] (A) at (1.95,0.8) {$A$};
  \node[blob] (B) at (1.95,-0.8) {$B$};
  \draw (O) -- (A); \draw (O) -- (B);
  \draw (A.south west) .. controls (1.55,0.2) and (1.55,-0.2) .. (B.north west);
  \draw (A.south east) .. controls (2.35,0.2) and (2.35,-0.2) .. (B.north east);
  \draw (A) -- (2.95,1.25); \draw (B) -- (2.95,-0.45); \draw (B) -- (2.95,-1.25);
  #1}
\newcommand{\panelA}{%
\begin{tikzpicture}[fone]
  \figtopo{%
  \draw[double, double distance=1.1pt] (-0.85,0) -- (O.west) node[pos=0.4, above] {$q$};
  \path (O) -- (A) node[pos=0.25, above, sloped] {$r$};
  \path (O) -- (B) node[pos=0.25, below, sloped] {$s$};
  \node at (1.43,0.3) {$l$}; \node at (2.47,0.3) {$k$};
  \node[right] at (2.95,1.25) {$1$}; \node[right] at (2.95,-0.45) {$2$}; \node[right] at (2.95,-1.25) {$3$};
  \draw[cutline] (1.12,0.22) -- (0.96,0.62);
  \draw[cutline] (1.12,-0.22) -- (0.96,-0.62);
  \draw[cutline] (1.35,-0.15) -- (2.6,-0.15);}
  \node[plabel] at (1.05,-1.75) {(a)};
\end{tikzpicture}}
\newcommand{\treeregions}{%
  \fill[gray!13, rounded corners=5pt] (1.32,0.52) rectangle (2.5,1.08);
  \fill[gray!13, rounded corners=5pt] (1.32,-1.12) rectangle (3.0,-0.52);
  \node[font=\scriptsize, gray!55!black] at (1.9,1.22) {$A$};
  \node[font=\scriptsize, gray!55!black] at (2.16,-1.27) {$B$};}
\newcommand{\panelB}{%
\begin{tikzpicture}[fone]
  \treeregions
  \node[opvertex] (O) at (0.1,0) {};
  \coordinate (a1) at (1.55,0.8); \coordinate (a2) at (2.25,0.8);
  \coordinate (b1) at (1.55,-0.8); \coordinate (b2) at (2.25,-0.8); \coordinate (b3) at (2.75,-0.8);
  \draw[scalar] (-0.85,0) -- (O) node[pos=0.4, above] {$H$};
  \node[below=0.6mm of O, font=\scriptsize] {$H\tr G^2$};
  \draw[gluon] (O) -- (a1);
  \draw[gluon] (O) -- (b1);
  \draw[gluon] (a1) -- (a2); \draw[gluon] (b1) -- (b2); \draw[gluon] (b2) -- (b3);
  \draw[gluon] (a1) -- (b1);
  \draw[gluon] (a2) -- (b2);
  \draw[gluon] (a2) -- (3.0,1.25) node[right] {$g_1^+$};
  \draw[gluon] (b3) -- (3.25,-0.4) node[right] {$g_2^+$};
  \draw[gluon] (b3) -- (3.25,-1.2) node[right] {$g_3^+$};
  \foreach \v in {a1,a2,b1,b2,b3} \fill (\v) circle (0.9pt);
  \node[plabel] at (1.05,-1.75) {(b)};
\end{tikzpicture}}
\newcommand{\panelC}{%
\begin{tikzpicture}[fone]
  \treeregions
  \node[opvertex] (O) at (0.1,0) {};
  \coordinate (a1) at (1.55,0.8); \coordinate (a2) at (2.25,0.8);
  \coordinate (b1) at (1.55,-0.8); \coordinate (b2) at (2.25,-0.8); \coordinate (b3) at (2.75,-0.8);
  \draw[double, double distance=1.1pt] (-0.85,0) -- (O) node[pos=0.4, above] {$q$};
  \node[below=0.6mm of O, font=\scriptsize] {$\tr\phi^2$};
  \draw[scalar] (O) -- (a1);
  \draw[scalar] (O) -- (b1);
  \draw[scalar] (a1) -- (a2); \draw[scalar] (b1) -- (b2); \draw[scalar] (b2) -- (b3);
  \draw[susy] (a1) -- (b1);
  \draw[susy] (a2) -- (b2);
  \draw[scalar] (a2) -- (3.0,1.25) node[right] {$\bar\phi_1$};
  \draw[scalar] (b3) -- (3.25,-0.4) node[right] {$\bar\phi_2$};
  \draw[gluon] (b3) -- (3.25,-1.2) node[right] {$g_3^+$};
  \foreach \v in {a1,a2,b1,b2,b3} \fill (\v) circle (0.9pt);
  \node[plabel] at (1.05,-1.75) {(c)};
\end{tikzpicture}}
\newcommand{\panelD}[1]{%
\begin{tikzpicture}[fone]
  \ifnum#1=1
    \fill[gray!10, rounded corners=6pt] (1.25,-1.3) rectangle (2.5,1.3);
    \node[font=\scriptsize, gray!45!black] at (1.88,1.43) {low scale};
  \fi
  \draw[double, double distance=1.1pt] (-0.85,0) -- (-0.36,0) node[pos=0.4, above] {$q$};
  \ifnum#1=1
    \node[circle, draw, fill=white, minimum size=8mm, inner sep=0pt, font=\scriptsize] (H) at (0,0) {hard};
  \else
    \node[blob] (H) at (0,0) {$O$};
  \fi
  \foreach \y/\i in {1.0/1, 0/2, -1.0/3} {
    \coordinate (v\i) at (1.75,\y);
    \draw (H) -- (v\i) node[pos=0.55, above, sloped, font=\scriptsize] {$p_\i$};
    \fill (v\i) circle (1.1pt);
    \draw (v\i) -- ++(0.75,0.22) node[right, font=\scriptsize] {$p_\i'$};
    \draw[gluon] (v\i) -- ++(0.75,-0.22) node[right, font=\scriptsize] {$p_\i''^{\,+}$};
  }
  \node[plabel] at (1.05,-1.75) {(d)};
\end{tikzpicture}}

\begin{document}

\title{Maximal transcendentality to all loops for Higgs plus three partons at the symbol level}

\author{Xing-Bo Yuan\,\orcidlink{0000-0002-5647-2563}}
\email{y@ccnu.edu.cn}
\affiliation{Institute of Particle Physics and Key Laboratory of Quark and Lepton Physics (MOE), Central China Normal University, Wuhan, Hubei 430079, China}

\begin{abstract}
We prove, at every loop order, that Higgs-plus-three-parton amplitudes in the heavy-top effective theory with adjoint quarks and the form factor of $\mathrm{tr}\,\phi^2$ in $\mathcal N=4$ super-Yang--Mills theory share their maximal-weight symbol for every helicity configuration and colour coefficient. We identify the mechanism behind the proof, which we call mixed-term exactness: on suitable cuts the integrands of the two theories differ only by total derivatives of rational forms and hence represent the same algebraic de Rham cohomology class. Known planar $\mathcal N=4$ results thus predict the leading-colour QCD symbol beyond three loops.
\end{abstract}

\maketitle

QCD and $\NFour$ super-Yang--Mills (SYM) theory are related in more than their gluons~\cite{Bern:1994cg}. A subtler relation, observed beyond one loop, is the maximal transcendentality principle (MTP)~\cite{Kotikov:2002ab,Kotikov:2004er}. Transcendental weight counts iterated integrations: a logarithm has weight one, $\mathrm{Li}_n$ and $\zeta_n$ have weight $n$, and weights add in products. The MTP states that, for suitable quantities, the part of highest weight in QCD, with the quarks given adjoint colour, equals the corresponding quantity in $\NFour$ SYM.

The MTP has been verified well beyond the anomalous dimensions of twist-two operators, where it was first observed~\cite{Kotikov:2002ab,Kotikov:2004er,Moch:2004pa,Henn:2019swt,Li:2014afw,Sobko:2026pcm}, for example for the four-loop cusp anomalous dimension~\cite{Henn:2019swt} and for the soft-virtual corrections to Higgs production at three loops~\cite{Li:2014afw}. In gauge theory it remains a conjecture, tested order by order by computing both sides, and it does not hold in general: it fails for four- and five-gluon amplitudes, whose rational prefactors differ in the two theories~\cite{Dixon:2017nat}, for other operators~\cite{Ahmed:2019yjt}, and in a four-gluon example with the operator $\tr F^3$ unless the matter content is matched~\cite{Guo:2022pdw}.

Higgs plus three partons is among the most studied processes in this context~\cite{Brandhuber:2012vm,Gehrmann:2011aa,Jin:2019ile,Brandhuber:2017bkg,Jin:2018fak,Guo:2022pdw,Gehrmann:2024tds,Chen:2025hjet,Guan:2026qcd,Guan:2025sym,He:2026ffs,Dixon:2020bbt,Dixon:2022rse}. Its amplitudes in the heavy-top effective theory underlie Higgs-plus-jet production, and its $\NFour$ partner is the form factor of the protected operator $\tr\phi^2$. It was the first quantity with nontrivial kinematic dependence for which the MTP was found: at two loops the $\NFour$ remainder~\cite{Brandhuber:2012vm} equals the maximally transcendental part of the QCD remainders~\cite{Gehrmann:2011aa,Jin:2019ile}. The relation has since been proved at two loops for a class of form factors that includes this one~\cite{Guo:2022pdw}, and verified at three loops, first in leading colour~\cite{Gehrmann:2024tds} and then in full colour with adjoint quarks~\cite{Guan:2026qcd,Guan:2025sym}. These observations have a striking implication for the analytic structure of the amplitudes. At two loops, four successive discontinuities annihilate every term of weight below four, so the MTP implies that the remainders of the two theories have identical fourfold discontinuities. The analogous statement holds for sixfold discontinuities at three loops. For multiple polylogarithms, this information is encoded in the symbol~\cite{Goncharov:2001iea,Goncharov:2010jf}.

In this Letter we establish the MTP for this process at the level of the symbol to all orders in perturbation theory. Our result consists of two statements. At $L$ loops, no symbol word in either theory has more than $2L$ letters,
\begin{equation}
\Ss_rQ=\Ss_rS=0\qquad(r>2L).
\label{eq:T1}
\end{equation}
Here $\Ss_r$ denotes the generalized symbol of length $r$. As explained in the main text, it reduces to the ordinary symbol for multiple polylogarithms, and it is needed because the functions that occur at higher loops are not known. Furthermore, at the maximal possible length $2L$ the symbols of the two theories coincide, in every grade and in particular for the parts of highest weight,
\begin{equation}
\Ss_{2L}(Q-S)=0.
\label{eq:T2}
\end{equation}
Here $Q$ and $S$ denote the $L$-loop hard functions in QCD and for the form factor of $\tr\phi^2$ in $\NFour$ SYM, respectively, obtained by dividing each amplitude by its tree-level value and subtracting its infrared poles. Both relations hold separately for every helicity configuration, every colour coefficient and every power of $n_f$, the number of massless adjoint quark flavours in QCD.

The origin of this agreement can already be seen before integration. Although the two theories have different particle content, on a suitable set of cuts the difference between their integrands is a total derivative of a rational form and hence invisible to the maximal-weight symbol. We first illustrate this mechanism, which we call mixed-term exactness, at two loops and then explain why it persists to all orders.

\begin{figure*}[t]
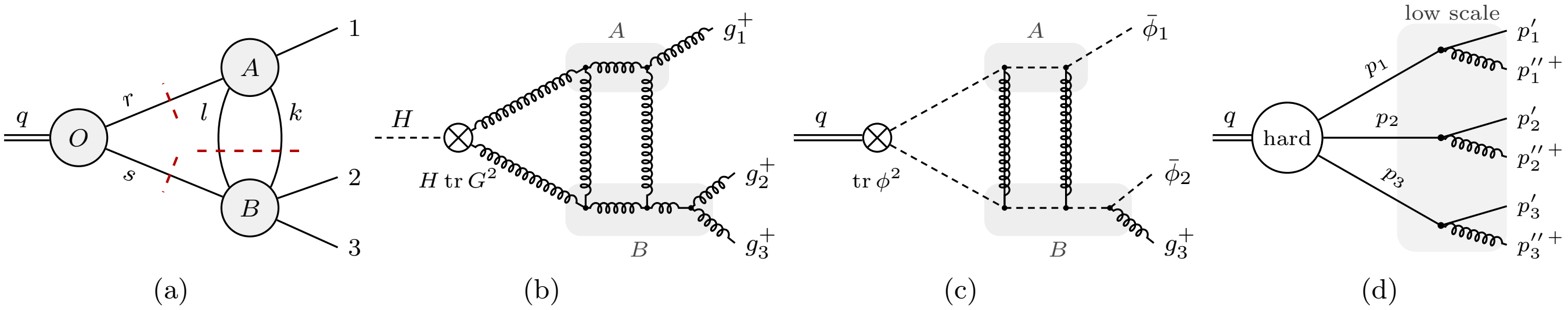

\centering
\sbox{\figbox}{\makebox[\textwidth]{\panelA\hfill\panelB\hfill\panelC\hfill\panelD{1}}}%
\figsize{cut*}\usebox{\figbox}
\caption{(a) A class of two-loop contributions; the red dashed lines mark the cut used in the text. (b), (c) Examples of diagrams in this class, in QCD and in $\NFour$ SYM. (d) The auxiliary family with six external lines used in the proof; its hard part is the complete three-parton amplitude.}
\label{fig:cut}
\end{figure*}

\section{A two-loop example}
\label{sec:example}

We illustrate the core of the proof with a class of two-loop contributions, shown in Figs.~\ref{fig:cut}(a)--\ref{fig:cut}(c). At two loops the MTP has been studied in detail for this process and related form factors~\cite{Brandhuber:2012vm,Gehrmann:2011aa,Jin:2019ile,Brandhuber:2017bkg,Jin:2018fak,Guo:2022pdw}, and the on-shell tools of Refs.~\cite{Elvang:2013cua,Bern:2009xq,ArkaniHamed:2012nw} are well suited to this example.

Weight comes from logarithms, and logarithms come from the singularities of the integrand. Consider the contribution to these singularities from the cut of Fig.~\ref{fig:cut}(a). We take one colour-ordered term of two two-loop integrands: that of the QCD amplitude for $H\to g_1^+g_2^+g_3^+$ without closed quark loops, with the Higgs boson coupled to gluons through the effective vertex $H\,\tr\,G_{\mu\nu}G^{\mu\nu}$, and that of the form factor of $\tr\phi^2$ in $\NFour$ SYM with two scalars $\bar\phi_1,\bar\phi_2$ and a gluon $g_3^+$. Each is divided by its tree-level value. On this cut the integrand factorizes into a product of three tree amplitudes: the operator vertex, which emits the lines $r$ and $s$; a tree $A$ with the lines $r,k,l$ and the external leg 1; and a tree $B$ with the lines $s,k,l$ and the legs 2 and 3.

In QCD only gluons cross this cut, and the helicity selection rules of the trees~\cite{Parke:1986gb,Elvang:2013cua} and of the Higgs vertex~\cite{Dixon:2004za} leave exactly two helicity assignments: the helicities of $(r,s,k,l)$ are $(-,-,+,+)$ or $(-,-,-,-)$, those of $r$ and $l$ taken at $A$ and those of $s$ and $k$ at $B$. More conveniently, labelling each internal line by the tree at which it carries negative helicity, the two assignments are
\begin{equation}
o:\ (r,s,k,l)\ \mapsto\ \begin{cases}(A,B,A,B), & o=o_1,\\ (A,B,B,A), & o=o_2.\end{cases}
\label{eq:assign}
\end{equation}
By the Parke--Taylor formula~\cite{Parke:1986gb,Elvang:2013cua} the numerators corresponding to $o_1$ and $o_2$ are $P_1^4$ and $P_2^4$, with $P_1=\langle rk\rangle\langle sl\rangle$ and $P_2=\langle rl\rangle\langle ks\rangle$; the factor $(q^2)^2$ of the Higgs vertex cancels against the tree amplitude~\cite{Dixon:2004za}. In $\NFour$ SYM all states of the multiplet cross the cut, and their sum is a Grassmann integral over four variables $\eta^I$ per line, $I=1,\dots,4$~\cite{Bern:2009xq,Elvang:2013cua}. For each $I$ the integrand is a product of linear forms with the coefficients of momentum conservation at $A$ and $B$, so each integral is a determinant~\cite{Bern:2009xq}. For each of the two indices not carried by the external scalars it is the determinant of momentum conservation, $P_1+P_2$. For each of the other two, the operator fixes the states on $r$ and $s$, and after division by the tree numerator $\langle12\rangle^2$~\cite{Brandhuber:2010ad} the Schouten identity reduces the integral to $P_1+P_2$ as well. Hence
\begin{equation}
N_{\Qt}=P_1^4+P_2^4,\qquad N_{\St}=(P_1+P_2)^4 .
\label{eq:statesums}
\end{equation}

The two theories share everything else. Take the spinor directions $\lambda_i=(1,x_i)$ of $r,s,k,l$ as coordinates on the four-dimensional cut space. Solving momentum conservation at $A$ and $B$ for the $\tilde\lambda$'s gives the Jacobian $\Delta^{-2}$, where $\Delta=\langle rs\rangle\langle kl\rangle=P_1+P_2$ by the Schouten identity. For the cyclic orders $(r,1,k,l)$ at $A$ and $(s,l,k,2,3)$ at $B$, the Parke--Taylor denominators together with the operator vertex denominator supply another factor of $\Delta^{-2}$. The integrands of both theories therefore carry the denominator
\begin{equation}
\frac{1}{(P_1+P_2)^4}=\underbrace{\frac{1}{\Delta^2}}_{\text{Jacobian}}\ \underbrace{\frac{1}{\Delta^2}}_{\text{trees}}\,.
\label{eq:jacobian}
\end{equation}
That the two factors are equal is no coincidence: both arise as Jacobians~\cite{LongPaper}. Together with the measure $\prod_idx_i$, the factor common to both theories, apart from the numerators, is
\begin{equation}
\frac{1}{\Delta^4}\,\frac{dx_l\wedge\nu}{\langle lr\rangle\langle sl\rangle},
\label{eq:common}
\end{equation}
with $\nu=dx_r\wedge dx_s\wedge dx_k/(\langle r1\rangle\langle1k\rangle\langle k2\rangle\langle23\rangle\langle3s\rangle)$, up to a constant and orientation. The integrands of the two theories are therefore
\begin{align}
\omega_{\St}&=\frac{(P_1+P_2)^4}{(P_1+P_2)^4}\,\frac{dx_l\wedge\nu}{\langle lr\rangle\langle sl\rangle}=\frac{dx_l\wedge\nu}{\langle lr\rangle\langle sl\rangle},\nonumber\\
\omega_{\Qt,0}&=\frac{P_1^4+P_2^4}{(P_1+P_2)^4}\,\frac{dx_l\wedge\nu}{\langle lr\rangle\langle sl\rangle}.
\label{eq:integrands}
\end{align}
where the subscript $0$ marks the part of order $n_f^0$, with gluons on $k$ and $l$. The two theories thus differ only by the mixed terms.

To make the comparison transparent, we change variables by putting $w=P_2/\Delta$, so that $1-w=P_1/\Delta$. It is then straightforward to write the two integrands as
\begin{align}
\omega_{\St}&=\frac{1}{w(1-w)}\,dw\wedge\nu,\nonumber\\
\omega_{\Qt,0}&=\frac{(1-w)^4+w^4}{w(1-w)}\,dw\wedge\nu,
\label{eq:forms}
\end{align}
where the factor $1/(x_s-x_r)$ has been absorbed into $\nu$. Subtracting them, we arrive at the central fact of the example: although the two integrands differ, their difference is the total derivative of a rational form,
\begin{equation}
\omega_{\St}-\omega_{\Qt,0}=d\Big[\big(4w-w^2+\tfrac23w^3\big)\,\nu\Big].
\label{eq:exact}
\end{equation}
It therefore has no residue in $w$, and cannot produce a logarithm in this variable. In other words, the two forms represent the same algebraic de~Rham cohomology class,
\begin{equation}
[\omega_{\Qt,0}]=[\omega_{\St}],
\label{eq:class}
\end{equation}
on the complement of their poles in this chart.

The equality of the two cohomology classes can also be seen directly from the residues. The only logarithmic singularities in $w$ are at $w=0$ and $w=1$, where the two forms have identical residues $+\nu$ and $-\nu$, respectively; at $w=\infty$, where $\Delta=0$, both residues vanish. In QCD only one helicity assignment contributes at each endpoint, $o_1$ at $w=0$ and $o_2$ at $w=1$. In $\NFour$ SYM the agreement holds only after summing over the full multiplet: individual fermion and scalar contributions need not vanish there.

The same mechanism shows, on this cut, why closed fermion loops do not contribute at maximal length. Let the internal lines $k$ and $l$ be adjoint fermions instead, forming a closed loop in QCD. The supersymmetric Ward identities give numerators proportional to $P_1^3P_2$ and $P_1P_2^3$~\cite{Elvang:2013cua}. Both vanish at the two logarithmic endpoints, so that the integrands become multiples of $(1-w)^2dw\wedge\nu$ and $w^2dw\wedge\nu$, respectively. These form the part $\omega_{\Qt,1}$ of order $n_f$, and each contribution is exact on this cut:
\begin{equation}
[\omega_{\Qt,1}]=0.
\label{eq:classnf}
\end{equation}

We call the mechanism at work in this two-loop example mixed-term exactness: the two theories differ only by mixed terms, and each of them is the total derivative of a rational form. It works because the Jacobian of the cut carries $\Delta^{-4}$, which the $\NFour$ state sum $\Delta^4$ cancels exactly, so that in the variable $w$ the $\NFour$ integrand has no singularity where the Jacobian blows up.

\section{From two loops to all loops}
\label{sec:from}

Extending the mechanism shown in the two-loop example to all loops raises many questions. Below we show how our proof~\cite{LongPaper} treats the most important of them.

\textit{Weight and symbol beyond polylogarithms.}---Through three loops these amplitudes are multiple polylogarithms with algebraic prefactors~\cite{Guan:2026qcd,Guan:2025sym}, for which weight and symbol have their usual meaning~\cite{Goncharov:2001iea,Goncharov:2010jf}; for example, $d\,\mathrm{Li}_2(x)=-\log(1-x)\,d\log x$ gives the symbol $-(1-x)\otimes x$. Weight and symbol length must be distinguished: $\mathrm{Li}_4(x)$ and $\zeta_3\log x$ both have weight four, but the second is a word of length one, $x$, with the constant $\zeta_3$ as coefficient. Generalizations of weight and symbol beyond multiple polylogarithms have been explored in Refs.~\cite{Bourjaily:2022bwx,Broedel:2018qkq,Brown:2015fyf}. An all-order proof must define and control both without knowing in advance which classes of functions, or which letters, occur. We do this with two geometric properties of Feynman integrals, their Hodge structure and their monodromy.

At Euclidean points with rational kinematic ratios, the Laurent coefficients of dimensionally regularized Feynman integrals are periods~\cite{Bogner:2007mn}: integrals of algebraic differential forms over domains bounded by algebraic varieties, the simplest being $\log x=\int_1^x dt/t$. As the kinematics vary, a period $F=\langle b,v\rangle$ pairs an algebraic differential form $v$ with a flat family $b$ of integration cycles. The underlying geometry carries a variation of mixed Hodge structure $V$~\cite{Deligne:1971,Brown:2015fyf}, and $[V,b,v]$ is a period frame (End Matter). A splitting $\sigma$ of the Hodge filtration compatible with products~\cite{Ziegler:2011} decomposes $v$ into components $e^\sigma_pv$ of Hodge index $p$. For an iterated integral $F$ of $n$ logarithmic forms, in the frame given by its iterated-integral representation, only the component of Hodge index $n$ is present, so the Hodge index equals the usual transcendental weight. Inspired by this, we generalize transcendental weight by defining the grade-$p$ component of a period $F=\langle b,v\rangle$ with a specified frame as
\begin{equation}
\gr^\sigma_pF=\langle b,e^\sigma_pv\rangle ,
\label{eq:grade}
\end{equation}
so that $\gr^\sigma_nF=F$ in the polylogarithmic case. Bounds on Hodge indices follow from the geometry of the integration problem, before any integral is evaluated.

To generalize the symbol, recall that analytic continuation around a divisor $D$ changes $\log\ell$ by $2\pi i\,\mathrm{ord}_D\ell$. We introduce a family of tests, which we call meridian tests, that extends this observation to general periods, including those with non-unipotent monodromy. From the logarithm of the unipotent part of the monodromy around $D$, brought to Hodge type $(-1,-1)$ and normalized by $-1/(2\pi i)$, we construct an operator $\widetilde T_D$ (End Matter). A meridian test of length $r$ applies $r$ such operators to $e^\sigma_pv$ and pairs the result with $b$. The tests of length $r$ on the grade $\gr^\sigma_pF$ form $\Ss_r\gr^\sigma_pF$, and the generalized symbol of length $r$ collects them for all grades and splittings, $\Ss_rF=(\Ss_r\gr^\sigma_pF)_{p,\sigma}$. Tests obey the shuffle rule on products and vanish on constants. We write $\len F\le n$ when all tests longer than $n$ vanish, in every grade and splitting. For an iterated integral of $n$ $d\log$ forms, the test of length $n$ evaluates the symbol by replacing the $i$th letter $\ell_i$ of each word with $-\mathrm{ord}_{D_i}\ell_i$ and multiplying; since divisors distinguish letters up to constants, these tests recover the ordinary symbol. The key feature of our construction is that each test operator lowers the Hodge index by exactly one. This allows us to translate geometric bounds on Hodge indices into bounds on symbol length, independently of the analytic complexity of the functions involved.

\textit{From integrands to hard functions.}---The two-loop example concerns four-dimensional integrands on a cut, whereas the hard functions are defined only after dimensional regularization and infrared subtraction, so statements about the former must be carried to the latter. Taking the external legs slightly off shell introduces an infrared scale, but the tree-level identities underlying mixed-term exactness require on-shell external states. To reconcile these requirements, we introduce a method which we call external-leg doubling [Fig.~\ref{fig:cut}(d)]: each external momentum is split into two massless momenta, $p_i=p_i'+p_i''$, with $p_i^2=\tau\kappa_i$, where $p_i'$ carries the original external state and $p_i''$ is a positive-helicity gluon, and analytic regulators are added. For this auxiliary family with six external lines, we prove~\cite{LongPaper} that after local subtractions the renormalized coefficients are regular at $\epsilon=0$ with the analytic regulators kept fixed, and that their values there are strictly four-dimensional integrals plus local insertions, each of which costs at least one level. We further prove that at leading power in $\tau$ the Born-normalized Green function of the family factorizes as
\begin{equation}
G=\widetilde M\,R^*,
\label{eq:fact}
\end{equation}
where $\widetilde M$ is the finitely renormalized on-shell three-parton amplitude and $R^*$ contains the soft and collinear contributions. At $m$ loops, the relevant finite part of $\log R^*$ is a polynomial of degree at most $m+1$ in $X_i=-\log\kappa_i$ with constant coefficients; since $m+1<2m$ for $m\ge2$, it cannot contribute at maximal length beyond one loop. Finally, a linear map carries the highest Hodge component of the four-dimensional integrand class of the family to the highest grade of the hard coefficient, so that any vanishing established for four-dimensional integrands survives integration. Throughout, we assume that renormalized Feynman rules compute the amplitudes and that dimensional reduction is a consistent scheme for $\NFour$ SYM~\cite{Stockinger:2005gx,Gnendiger:2017pys}.

\textit{Highest weight is detected on four-dimensional cuts.}---The two-loop example concerns one colour-ordered term on one cut. At an arbitrary loop order we must know whether, and by how many cuts, the part of highest weight of an amplitude after integration is determined. As shown above, at $m$ loops only the strictly four-dimensional part of the integrand, with no $\epsilon$-scalars, reaches the highest Hodge level $2m$, so four-dimensional cuts suffice; after Born normalization this part is a rational differential form. Taking a cut amounts to taking residues of this form along a set of propagator quadrics, which gives a product of complete tree amplitudes, summed over internal states, times the cut measure. We call critical cuts the components of a cut with $h$ internal lines that have the expected codimension $h$. The key result is a highest-weight detection theorem~\cite{LongPaper}: the residues on finitely many critical cuts, taken together, detect the component of highest Hodge level. It turns a question about integrated amplitudes into finitely many algebraic statements about products of tree amplitudes. To show that this component vanishes for a given difference, it therefore suffices to show that the difference of the cut forms is exact on a dense open subset of every critical cut, without reconstructing the full amplitudes.

\textit{Mixed-term exactness at all loop orders.}---The mechanism behind Eq.~\eqref{eq:exact}, found on one cut at two loops, must now hold at every loop order. Since only critical cuts are needed, a remarkable simplification occurs: the rank conditions on the cut equations, together with helicity selection rules, imply that an $m$-loop critical cut with $h$ internal lines contains exactly $m$ MHV and $h-2m$ three-point anti-MHV tree amplitudes, besides the operator vertex~\cite{LongPaper}. No NMHV or higher tree amplitudes are needed at any loop order. Consider an arbitrary critical cut. As in the two-loop example, a single matrix $C$, that of momentum conservation at the trees, also governs the Grassmann integrals of the supersymmetric state sum. Expanding its determinant by vertices gives $\Delta=\det C=\sum_oP_o$, where $o$ labels the helicity assignments of the internal gluons allowed on this critical cut. For the all-plus gluon configuration without closed fermion loops, the state sums and the common Jacobian factor are therefore
\begin{equation}
N_{\Qt}=\sum_oP_o^4,\qquad N_{\St}=\Big(\sum_oP_o\Big)^4,\qquad J=\Delta^{-4}.
\label{eq:allloopsums}
\end{equation}
Although the number of assignments grows with the loop order, each mixed term can still be shown to be exact in a single variable. For a mixed term $P_{o_1}P_{o_2}P_{o_3}P_{o_4}$ of $N_{\St}-N_{\Qt}$, choose an internal line on which the four assignments disagree. Its scale $u$ remains a free coordinate on the cut, $\Delta=\Delta_0+\Delta_1u$, and the term takes the form
\begin{equation}
\frac{u^{j-1}\,du\wedge\nu}{(\Delta_0+\Delta_1u)^4},\qquad 1\le j\le3,
\label{eq:mixedterm}
\end{equation}
with $\Delta_0$, $\Delta_1$ and $\nu$ independent of $u$. For $\Delta_1\neq0$, expanding $u^{j-1}$ in powers of $\Delta$ leaves only $\Delta^{-4}$, $\Delta^{-3}$ and $\Delta^{-2}$, each with a rational primitive; for $\Delta_1=0$ the form is polynomial in $u$. Thus mixed-term exactness persists on every critical cut at every loop order. The remaining comparisons, involving closed fermion loops, different external helicities, quark amplitudes and the opposite chiral half of the operator, follow from the same detection theorem, supplemented by tree-level selection rules, supersymmetric Ward identities~\cite{Elvang:2013cua}, the chiral decomposition of $H\tr G^2$~\cite{Dixon:2004za}, Bose symmetry, parity and induction.

\textit{Length from Hodge level.}---We prove a symbol-level version of the familiar rule that the transcendental weight of an $m$-loop amplitude is at most $2m$, for the hard functions considered here. Since each meridian operator lowers the Hodge index by one, a period with Hodge indices between $0$ and $n$ has symbol length at most $n$. The two bounds can be established using different representations of the same element of the frame algebra (End Matter), with the lower bound supplied by the Feynman-parametric representation. For the upper bound, the analytic regulators $\delta_i$ of the auxiliary family are generic exponents on auxiliary factors of the integrand. We expand along a generic line $\delta=\rho\,\hat\delta$ with a fixed direction $\hat\delta$: after local subtractions we set $\epsilon=0$ and expand in $\rho$. From bounds on the Hodge numbers of the integration spaces we prove~\cite{LongPaper} that the coefficient of $\rho^j$ at $m$ loops has Hodge level at most
\begin{equation}
\begin{cases}2m+j, & j\ge0,\\ 2m+j-1, & j<0.\end{cases}
\label{eq:window}
\end{equation}
The extra suppression for $j<0$ is crucial. In any product contributing to the coefficient of $\rho^0$, the regulator orders sum to zero, so any mixing of positive and negative orders costs at least one Hodge level. After a suitable finite renormalization, local counterterm insertions and finite constants likewise cost at least one level, while the lower-order terms induced by the finite renormalization are controlled by induction. Together with the factorization and the linear map above, this gives
\begin{equation}
\len\big([a^m]\log h_\lambda\big)\le2m.
\label{eq:lenbound}
\end{equation}

\textit{Universality.}---The argument so far considers the all-plus gluon configuration in QCD. We now show that all other configurations, with other external helicities or quarks, share its part of maximal length, while the coefficients of positive powers of $n_f$ have none, and thereby complete the proof. We use the all-plus gluon amplitude at $t=n_f=0$, denoted by $\Qt_0$, as a common reference, and work with the logarithmic coefficients $C_{X,m}=[a^m]\log h_X$. We first compare all configurations of $\Qt$ with $\Qt_0$: the cut identities and the factorization established above yield, by induction on $m$, $\len\Pi_c([t^k]C_{\lambda,m}-\mathbf 1_{k=0}C_{\Qt_0,m})\le2m-1$. Only at one loop can the low-scale logarithm contribute at maximal length, and here the adjoint representation of the quarks plays a crucial role. For three adjoint partons, colour conservation gives $2\mathbf T_i\cdot\mathbf T_j=-N$ for $i\neq j$. The one-loop infrared poles then fix the quadratic part of the low-scale logarithm to $N\sum_iX_i^2$, independently of helicity, particle species and $n_f$~\cite{Catani:1998bh,LongPaper}, so it cancels in the comparison. We next compare $\Qt_0$ with $\St$. The same auxiliary construction applies to every admissible renormalization of $\St$ defined in the End Matter, and, starting from the well-known one-loop results given there, mixed-term exactness on the critical cuts gives, by induction, $\len\Pi_c(C_{\Qt_0,m}-C_{\St,m})\le2m-1$. The length bound $2m$ for $\St$ follows immediately from that for $\Qt_0$, and combining the two comparisons gives
\begin{equation}
\len\Pi_c\big([t^k]C_{\lambda,m}-\mathbf 1_{k=0}C_{\St,m}\big)\le2m-1.
\label{eq:combined}
\end{equation}
Upon exponentiation, every term in the difference of the hard functions contains at least one difference of logarithmic coefficients. Since lengths are subadditive under products by the shuffle rule, its length at order $a^L$ is at most $2L-1$, i.e., Eq.~\eqref{eq:T2}; with Eq.~\eqref{eq:lenbound} and the bound for $\St$, the same expansion gives Eq.~\eqref{eq:T1}.

\section{Conclusions and outlook}
\label{sec:conclusions}

We have established the maximal transcendentality principle at the symbol level for Higgs plus three partons to all orders in perturbation theory. At $L$ loops, the symbol length of either hard function is bounded by $2L$, and that of their difference by $2L-1$. These results hold for every helicity configuration, every colour coefficient and every power of $n_f$, independently of the classes of functions encountered at higher loops. The complete proof is given in a companion paper~\cite{LongPaper}.

The physical origin of this agreement lies in mixed-term exactness. Despite the different particle content of the two theories, the mixed terms arising from the sums over intermediate states are total derivatives of rational forms on critical cuts. The highest-weight detection theorem, together with external-leg doubling, carries this cancellation to the integrated hard functions without evaluating the loop integrals.

The planar $\NFour$ form factor, known through at least eight loops~\cite{Dixon:2020bbt,Dixon:2022rse}, thus predicts the leading-colour QCD symbol beyond three loops. At four loops, the explicit prediction given in the End Matter contains $158\,256$ nonzero words.

This work opens several directions. Extending the MTP to the full functions of maximal weight requires control over transcendental constants multiplying shorter words and over the constants of integration. We expect the framework developed here to provide a foundation for such an extension~\cite{FunctionMTP}.

The fourth powers in Eq.~\eqref{eq:allloopsums} arising from gluon helicity, supersymmetry and the cut Jacobian coincide. Remarkably, replacing the fourth powers in both state sums by $n$th powers and the Jacobian by $\Delta^{-m}$ preserves mixed-term exactness if and only if $m\ge n$, even when the Jacobian is no longer completely cancelled. This may hint at a broader universality of the physics at maximal transcendental weight across different theories and processes~\cite{FunctionMTP}.

Finally, the pure terms themselves have a simple structure. The cancellation of the Jacobian in Eq.~\eqref{eq:integrands} persists on critical cuts at every loop order. Moreover, writing $p_o=P_o/\Delta$, we find $[p_o^4\omega_{\St}]=[p_o\omega_{\St}]$, since all other terms in the expansion of $p_o(\sum_{o'}p_{o'})^3$ are mixed and hence exact. At two loops, for fixed cyclic orderings, $\omega_{\St}$ is a constant times a wedge product of $d\log$ forms, and we expect the same on every critical cut. Its logarithmic residues may then provide a way to reconstruct the maximal-weight symbol common to both theories directly from the cuts.

\section*{Acknowledgments}
\begin{acknowledgments}
The author thanks Yu Jia for his encouragement on this topic. This work is supported by the National Natural Science Foundation of China under Grant Nos.~12575099, 12635005 and 12135006, and by the Fundamental Research Funds for the Central Universities under Grant Nos.~CCNU26IA32 and 30101260382. The derivations in this paper and the editing of the manuscript were assisted by AI tools. The author takes full responsibility for the content.
\end{acknowledgments}

\section*{End Matter}

\textit{Conventions.}---The partons have incoming momenta $p_i$, $q=p_1+p_2+p_3$ and $s_{ij}=(p_i+p_j)^2$; we work in the Euclidean region with $x=s_{12}/q^2$, $y=s_{13}/q^2$, $z=s_{23}/q^2$, $x+y+z=1$, and at $\mu^2=-q^2$, where the coupling $a=g^2/(16\pi^2)$ is evaluated. Colour invariance puts every coefficient on the Born colour tensor $f^{a_1a_2a_3}$~\cite{LongPaper}. Divided by its Born amplitude, each amplitude becomes a series $M_\lambda(a,t,\epsilon)$ or $M_{\St}(a,\epsilon)$ equal to one at tree level, where $t$ counts closed fermion circuits. Because the colour space is one-dimensional, the infrared subtraction needs no factorization formula: with $\pp$ keeping the pure poles in $\epsilon$, $Z=\exp(\pp\log M)$ is the unique pure-pole series for which $Z^{-1}M$ is finite, and the hard function $h=Z^{-1}M|_{\epsilon=0}$ satisfies $\log h=\CT\log M$, where $\CT$ takes the coefficient of $\epsilon^0$. For $\Qt$, $\tr_FT^aT^b=\delta^{ab}/2$, and Feynman gauge with ghosts is used; other kinematic regions follow by analytic continuation. In $\St$, $\phi=(X_1+iX_2)/\sqrt2$, and the chirality matrix is that of 't~Hooft, Veltman, Breitenlohner and Maison~\cite{tHooft:1972fi,Breitenlohner:1977hr,Stockinger:2005gx}.

\textit{Frames and grades.}---Let $K$ be the field of algebraic functions on a finite cover of a Zariski open of the kinematic plane. A frame $[V,b,v]$ consists of an admissible graded-polarizable variation of mixed Hodge structure $V$ of geometric origin, whose local monodromies are therefore quasi-unipotent, an algebraic de~Rham section $v$, and a flat Betti dual $b$ on a fixed branch. Frames are taken modulo bilinearity and the relation $[V,f^\vee b,v]=[V',b,fv]$ for morphisms $f$~\cite{Brown:2015fyf}; $R$ is their algebra tensored with $K$, and evaluation is the period pairing. Constants, such as counterterm coefficients, are frames of constant variations. A tensor splitting $\sigma$ of the Hodge filtration of the de~Rham fibre functor~\cite{Ziegler:2011} gives projectors $e^\sigma_p$ onto Hodge index $p$, applied to all frames at once, and $\gr^\sigma_p[V,b,v]:=[V,b,e^\sigma_pv]$. Each coefficient of Eq.~\eqref{eq:QS} is the evaluation of a specified element of $R$, built from the Feynman-parametric representations of the Laurent coefficients of the diagrams and from the counterterm constants. In the published results $\zeta_3$, for example, has grade three and length zero.

\textit{Meridian tests.}---Fix finitely many variations on a smooth cover $X$, a generic base point, and the Lie algebra $\mathfrak g$ of their joint algebraic monodromy group, a mixed Hodge structure at the base point, with reductive image $G^{\rm red}$ on $\mathrm{Gr}^W$. For a prime divisor $D$ on a smooth birational model of $X$ with based positive meridian $\gamma_D$, let $\mathcal N=\log\mathrm{Mon}_{\gamma_D,\rm un}=\mathcal N_0+\mathcal N_{-1}+\mathcal N_{-2}+\cdots$ in Deligne's splitting of $\mathfrak g$~\cite{Deligne:1971}, write $\mathcal N_{-1}=[\mathcal N_0,x]$ with $x\in\mathfrak g_{-1}$, put $\mathcal N'=e^x\mathcal Ne^{-x}$ and $T_D=-(2\pi i)^{-1}P_{\rm red}\mathcal N'_{-2}$, with $P_{\rm red}$ the projector onto $G^{\rm red}$-invariants, and let $\widetilde T_D$ be the lift of $T_D$ given by Deligne's splitting. The test of length $r$ is
\begin{equation}
\Tt_r(\gr^\sigma_pF;D_1,\dots,D_r)=b\,\widetilde T_{D_1}\cdots\widetilde T_{D_r}\,e^\sigma_pv .
\label{eq:test}
\end{equation}
Then $\widetilde T_D$ does not depend on $x$ and has Hodge type $(-1,-1)$, and the tests~\eqref{eq:test} depend only on the element of $R$, obey the shuffle rule on products, are linear over $K$ and vanish on constants~\cite{LongPaper}. $\len F\le d$ means that every test with $r>d$ vanishes, in every grade, for every splitting and every list of divisors on every finite cover. For a $d\log$ function $F$ of weight $n$, $\Tt_n(\gr^\sigma_nF;D_1,\dots,D_n)=(-1)^n\langle\Sym_nF,\mathrm{ord}_{D_1}\otimes\cdots\otimes\mathrm{ord}_{D_n}\rangle$.

\textit{Counting lemma.}---Let $\pi_q$ project onto the parts $I^{q,\bullet}$ of first Hodge index $q$ in Deligne's bigrading at the base point, and put $U_{r,p,q}(F)=\langle b\,\pi_q\widetilde T_{D_1}\cdots\widetilde T_{D_r},e^\sigma_pv\rangle$, so that $\sum_qU_{r,p,q}=\Tt_r$. By naturality of Deligne's projectors each $U_{r,p,q}$ depends only on the element of $R$. Since $\widetilde T_D$ has type $(-1,-1)$, $\pi_q\widetilde T_D=\widetilde T_D\pi_{q+1}$, hence $U_{r,p,q}=\langle b\,\widetilde T_{D_1}\cdots\widetilde T_{D_r}\pi_{q+r},e^\sigma_pv\rangle$. On a representative with all first Hodge indices $\le j$ this vanishes for $q+r>j$; on one with all indices $\ge0$ it vanishes for $q<0$. If one element of $R$ has both kinds of representative, every $U_{r,p,q}$ with $r>j$ vanishes, and its length is at most $j$. The Feynman-parametric representations of $\Qt$ have the lower bound; for $\St$ it holds up to terms whose length is bounded separately, and the bound is established for each output index separately~\cite{LongPaper}. Without the lower bound the conclusion fails: $(2\pi i)^{-1}\log^{2m}x$ has first indices $-1,\dots,2m-1$, and its length-$2m$ test at $q=-1$ is nonzero.

\textit{Exponentiation and normalization.}---The shuffle rule gives $\len(FG)\le\len F+\len G$, and constants have length zero. If $\len C_{X,m}\le2m$ for all $m$, every monomial in $[a^L]\exp C_X$ has length at most $2L$. If in addition $\len(C_{\lambda,m}-C_{\St,m})\le2m-1$ for $m\le L$, then $[a^L](h_\lambda-h_{\St})=[a^L]e^{C_{\St}}(e^{C_\lambda-C_{\St}}-1)$ is a sum of monomials each containing a difference factor, so its length is at most $2L-1$, and $\Ss_{2L}$ annihilates it in every grade. For the same reason a change $a=b+O(b^2)$ of the coupling, or a factor $h\mapsto(1+O(b))\,h$, with finite, regulator-independent constant coefficients that respect the colour and flavour conventions, leaves the tests of length $2L$ in grade $2L$ unchanged, whichever side it is applied to. A rescaling $a\mapsto2a$ of one side alone does not: it multiplies these tests by $2^L$.

\textit{Theories and hard functions.}---The theory $\Qt$ is SU($N$) gauge theory with $n_f$ massless Dirac fermions in the adjoint representation and one insertion of $O_H=-\tfrac14C_H\,H\,G^a_{\mu\nu}G^{a\,\mu\nu}$, with the external configurations
\begin{equation}
\lambda\in\{g^{+++},\,g^{-++},\,q^{-++},\,q^{-+-}\},
\label{eq:rows}
\end{equation}
an adjoint fermion pair being on legs 1 and 2 in the last two, together with all their permutations and parity images. $\Qt$ is regularized in the 't~Hooft--Veltman scheme~\cite{tHooft:1972fi,Gnendiger:2017pys} and renormalized in $\MSbar$, and the renormalized Wilson coefficient is divided out. The theory $\St$ is $\NFour$ SYM with the same gauge group and coupling and one insertion of $\tr\phi^2$, with external states $\bar\phi\bar\phi g^+$, regularized by dimensional reduction~\cite{Stockinger:2005gx,Gnendiger:2017pys} and renormalized by any member of a class $\SDR$ of complete local renormalizations, described below; the statements hold for every member. With $t:=n_f$ and $\Pi_c$ extracting the coefficient of a monomial $c$ in $N$, the functions of Eqs.~\eqref{eq:T1} and~\eqref{eq:T2} are
\begin{equation}
Q=\Pi_c[a^Lt^k]\,h_\lambda,\qquad S=\mathbf 1_{k=0}\,\Pi_c[a^L]\,h_{\St},
\label{eq:QS}
\end{equation}
for $L\ge1$ and $0\le k\le L$; each image of a configuration is compared with $S$ at the same kinematic point.

\textit{The scheme for $\St$.}---Loop momenta live in $D=4-2\epsilon$ inside the quasi-four-dimensional space of dimensional reduction, in its DRED or FDH form. The gauge field splits into $D$-dimensional components and $n_\epsilon$ $\epsilon$-scalars, with $n_\epsilon$ kept free in the algebra and set to $2\epsilon$ at the end; the six real scalars are internal fields; the fermions are four Majorana fields; $\{\gamma^\mu,\gamma^\nu\}=2g^{\mu\nu}$ on the quasi-four-dimensional space; $\bar\gamma_5=i\gamma^0\gamma^1\gamma^2\gamma^3$ anticommutes with the four-dimensional generators and commutes with the others; closed spinor traces are taken cyclically with $\bar\gamma_5$ at its vertices, with $\tr\mathbf 1=4$, and no Fierz identity is used on continued indices. The class $\SDR$ consists of the complete renormalizations of all proper functions by local counterterms of positive order on independent field components, in the massless power-counting family, that respect BRST symmetry in Feynman gauge, parity, the colour automorphism $T^a\mapsto-(T^a)^{\mathsf T}$ acting on the colour indices alone, without signs of the fields, and the reflection $X_2\mapsto-X_2$ and the exchange $X_1\leftrightarrow X_2$, each with the compensating sign of $X_3$ and its action on the Majorana index. Its members (i) keep the coupling unrenormalized, with the same $S_\epsilon=(4\pi)^\epsilon e^{-\epsilon\gamma_E}$ as for $\Qt$, (ii) keep $\tr\phi^2$ unrenormalized, and have (iii) kinematics-independent coefficients and (iv) coefficients polynomial in $N$. The proof requires one member to realize the physical form factor; the theorem holds for every member.

\textit{One loop.}---By $\log h=\CT\log M$, $C_{X,1}=[\epsilon^0]M_{X,1}$. From the published one-loop results~\cite{Guan:2026qcd,Guan:2026zenodo,Guan:2025sym,Brandhuber:2010ad},
\begin{align}
C_{\Qt_0,1}&=N\big[H+\tfrac13(xy+yz+zx)\big],\qquad C^{\rm pub}_{\St,1}=N\,H,\nonumber\\
H&=\tfrac92\zeta_2-2\textstyle\sum_i\mathrm{Li}_2(1-x_i)-\tfrac12\log^2(xyz).\nonumber
\end{align}
$H$ is symmetric in $x,y,z$, and both values have the weight-two symbol $N\mathcal W$ with $\mathcal W=2\sum_ix_i\otimes(1-x_i)-\sum_{i,j}x_i\otimes x_j$, the second sum including the diagonal. The proof needs more than the agreement of these values. For every member of $\SDR$ the cuts give the same $N\mathcal W$ modulo shorter terms. On a finite cover, and after removing constant terms, the one-loop frames are unipotent of Tate type with weights 0 to 4, so all tests of length 3 or more vanish. For the difference, the length-2 tests at output indices $q\ne0$ vanish by the two bounds of the counting lemma, so the full length-2 test is the part at $q=0$, which the symbol computes and which vanishes. Hence $\len(C_{\Qt_0,1}-C_{\St,1})\le1$ at every output index, the form in which the induction uses it.

\textit{The two-loop cut.}---Write $\lambda_i=(1,x_i)$ for $i=r,s,k,l$, so that $\langle ij\rangle=x_j-x_i$. Momentum conservation at $A$ and $B$, $-\lambda_r\tilde\lambda_r+\lambda_k\tilde\lambda_k+\lambda_l\tilde\lambda_l+\lambda_1\tilde\lambda_1=0$ and $-\lambda_s\tilde\lambda_s-\lambda_k\tilde\lambda_k-\lambda_l\tilde\lambda_l+\lambda_2\tilde\lambda_2+\lambda_3\tilde\lambda_3=0$, is linear in $(\tilde\lambda_r,\tilde\lambda_k,\tilde\lambda_l,\tilde\lambda_s)$, with the matrix of two-component columns
\begin{equation}
C=\begin{pmatrix}-\lambda_r&\lambda_k&\lambda_l&0\\ 0&-\lambda_k&-\lambda_l&-\lambda_s\end{pmatrix}.
\nonumber
\end{equation}
Its Laplace expansion along the rows of $A$ has two nonzero terms, $P_1$ and $P_2$, and $\det C=\langle rs\rangle\langle kl\rangle$. Supermomentum conservation has the same coefficients, so for each SU(4) index not carried by the external scalars the Berezin integral over $\eta_r,\eta_k,\eta_l,\eta_s$ is $\det C$~\cite{Bern:2009xq}. For each of the two indices carried by them, the operator vertex adds two linear forms and the external legs 1 and 2 add two variables, and the integral is $\langle12\rangle\det C$, the sum of the two minors in which the operator vertex takes $r$ and $s$. The Born numerators are $\langle12\rangle^2$ for $\St$~\cite{Brandhuber:2010ad} and $(q^2)^2$ for $\Qt$~\cite{Dixon:2004za}; the latter is reproduced by the operator vertex. Solving the $\tilde\lambda$ equations gives the measure $\prod_idx_i/\Delta^2$, and the denominators of the operator vertex and of the Parke--Taylor factors of $A=(r,1,k,l)$ and $B=(s,l,k,2,3)$ contain $\langle rs\rangle^2\langle kl\rangle^2=\Delta^2$. In the coordinates of the companion paper both factors $\Delta^{-2}$ arise as Jacobians, from eliminating the dotted and the undotted spinor components; in the spinor coordinates used here the second one appears through the denominators of the operator vertex and of the Parke--Taylor factors. The remaining dependence of $\omega_{\St}$ on $x_l$ is $dx_l/[(x_l-x_r)(x_l-x_s)]$, which equals $dw/[w(1-w)]$ up to a factor independent of $x_l$, since $w=\langle rl\rangle\langle ks\rangle/(\langle rs\rangle\langle kl\rangle)$. These identities, Eq.~\eqref{eq:exact} and the statement for general $n$ and $m$ in the Conclusions were checked symbolically.

\textit{Planar conversion.}---At $\mu^2=-q^2$, $\log h=[\epsilon^0]\log M$, since $\log Z$ has only poles. In the BDS form of the planar form factor, the terms of order $m\ge2$ other than the remainder contribute to $[\epsilon^0]\log M$ only combinations of $H$, $\log x_i$ and constants, of length at most two, and products preserve this deficit; so at top length $h=\exp(\alpha H+R)$. In Refs.~\cite{Dixon:2020bbt,Dixon:2022rse} the coupling is $g^2=\alpha$ and their variables $(u,v,w)$ are our $(x,z,y)$; this $w$ is unrelated to the variable $w$ of the two-loop example; $\mathcal E^{(1)}$ is that of Eq.~(4.2) of Ref.~\cite{Dixon:2020bbt} and Eq.~(2.12) of Ref.~\cite{Dixon:2022rse}, whereas the function $E^{(1)}$ of Eq.~(2.22) of Ref.~\cite{Dixon:2020bbt} differs from it by squares of logarithms. Since $\Gamma_{\rm cusp}/4=\alpha+O(\alpha^2)$, the factor $\exp[(\Gamma_{\rm cusp}/4-\alpha)\mathcal E^{(1)}]$ does not change the top length, which gives the second form of Eq.~\eqref{eq:planar}.

\textit{Consequences.}---(a)~\emph{The four-loop QCD symbol at leading colour.} Write $\alpha=Na$, $R$ for the planar remainder, and $\mathcal E=\exp(\Gamma_{\rm cusp}\mathcal E^{(1)}/4+R)$ for the BDS-like normalized form factor of Refs.~\cite{Dixon:2020bbt,Dixon:2022rse}, with $\mathcal E^{(1)}=2\sum_i\mathrm{Li}_2(1-1/x_i)$ and $x_i\in\{x,y,z\}$. Assume that these bootstrapped results represent the physical form factor in a member of $\SDR$. Then Eq.~\eqref{eq:T2} gives, for every configuration $\lambda$, and as an identity of ordinary symbols wherever the weight-$2L$ part is, modulo shorter words, a combination of iterated integrals of $d\log$ forms,
\begin{align}
\Sym_{2L}[a^LN^Lt^0]h_\lambda&=\Sym_{2L}[\alpha^L]\,e^{\alpha H+R}\nonumber\\
&=\Sym_{2L}[\alpha^L]\,\mathcal E\,e^{\alpha(H-\mathcal E^{(1)})},
\label{eq:planar}
\end{align}
where $H$ is the one-loop function given above, $H-\mathcal E^{(1)}=\sum_i\log^2x_i-\tfrac12\log^2(xyz)$ up to a constant, and products of symbols are shuffles. At four loops it predicts 158\,256 words (Table~\ref{tab:words}). No four-loop QCD amplitude was computed. The prediction concerns leading colour only; subleading colour, with 4506 words already at three loops, is not contained in it. On the line $x=z$ it has 3118 words in the letters $t$, $1-t$, $1-2t$, a natural first target for a future computation.

(b)~\emph{Closed fermion loops.} For every $k>0$ the top-length symbol of $[a^Lt^k]h_\lambda$ vanishes at every $L$, independently of the scheme for $\St$.

(c)~\emph{A length bound without supersymmetry.} At $L$ loops no test longer than $2L$ occurs in any coefficient of the hard function of this non-supersymmetric theory, whatever functions appear; it does not use the scheme for $\St$. The same bound holds for every colour coefficient of the $\NFour$ form factor, nonplanar ones included.

\begin{table}[b]
\caption{Number of nonzero words in the weight-$2L$ symbol of $\Pi_c[a^L]h_{\St}$ and of each adjoint-mapped QCD configuration at $t^0$, and in their difference, in the letters $x,y,z,1-x,1-y,1-z$. At $L\le3$ other powers of $N$ give zero on both sides, and so does every positive power of $t$. The row $L=4$ is the prediction of Eq.~\eqref{eq:planar}. Word counts depend on the choice of letters.}
\label{tab:words}
\begin{ruledtabular}
\begin{tabular}{ccccc}
$L$ & $c$ & $\NFour$ & each QCD $\lambda$ & difference \\
\hline
1 & $N$ & 12 & 12 & 0 \\
2 & $N^2$ & 222 & 222 & 0 \\
3 & $N^3$ & 5316 & 5316 & 0 \\
3 & $N$ & 4506 & 4506 & 0 \\
4 & $N^4$ & 158\,256 & (prediction) & --- \\
\end{tabular}
\end{ruledtabular}
\end{table}

\textit{Checks.}---Complete three-loop results are published for all four QCD configurations with full colour and all powers of $n_f$~\cite{Guan:2026qcd,Guan:2026zenodo}, and for the full-colour $\NFour$ form factor~\cite{Guan:2025sym}. From these files the weight-$2L$ symbols in Eq.~\eqref{eq:T2} were evaluated at $L=1,2,3$ for every power of $N$ and of $t$, with $\alpha_s/\pi=4a$ and the adjoint replacement; at three loops the quartic Casimir ratio of the quark amplitudes becomes $C^{(4)}_{AA}/(C_AD_A)=N^3/24+3N/2$. Two implementations using the same published data agree (Table~\ref{tab:words}); one of them recorded 499 comparisons, including two conventions for the adjoint map. At $L=1$ the comparison with $\St$ is an input of the proof, so only $L=2,3$ test it; the two source papers share authors and integral inputs, and Ref.~\cite{Guan:2026qcd} itself reports the agreement of the leading transcendental parts. At $L\le3$ the terms with closed fermion loops have no weight-$2L$ part at all. Evaluated from the files of Refs.~\cite{Dixon:2020bbt,Dixon:2022rse}, Eq.~\eqref{eq:planar} reproduces the leading-colour words at $L\le3$, and two implementations agree on all four-loop words. For QCD with fundamental quarks the statement concerns the adjoint image: with fundamental quarks the quark configurations already differ from $\St$ at one loop, as the published results show~\cite{Guan:2026qcd}, while the gluon configurations without closed quark loops are the same in both theories.

\bibliography{refs}

\end{document}